\documentclass[11pt,letterpaper]{article}
\usepackage[OT1]{fontenc}

\usepackage{amsmath,amssymb,amsfonts,mathtools,bm,cite}
\usepackage{booktabs,graphicx}
\usepackage[hidelinks,hypertexnames=false]{hyperref}
\allowdisplaybreaks[2]
\AddToHook{env/thebibliography/begin}{\raggedright}
\newcommand{\dd}{\mathrm{d}}

\newcommand{\GB}{\mathcal X_4}

\hypersetup{pdfauthor={Tianhao Wu},pdftitle={Spherical Entanglement in Lovelock-Horndeski Gravity},pdfkeywords={Gauge-Gravity Correspondence, Classical Theories of Gravity, AdS-CFT Correspondence}}
\begin{document}
\begin{center}
{\Large\bfseries Spherical Entanglement in Lovelock--Horndeski Gravity}

\vspace{20pt}
Tianhao Wu

\vspace{10pt}
{\itshape Department of Physics, University of Illinois Urbana--Champaign,\\ Urbana, Illinois 61801, USA}

\vspace{40pt}
\underline{ABSTRACT}
\end{center}

We compute spherical entanglement in five-dimensional Lovelock--Horndeski gravity with constant and exponential dilaton prefactors on exact linear-dilaton AdS backgrounds. Using the gravitational replica method, we derive the entropy functional and solve for the bulk surface ending on a boundary ball. At zero Gauss--Bonnet coupling, we find two coupling choices that preserve the hemisphere and allow exact entropy integrals. The unweighted area integral gives a quadratic ultraviolet divergence and a logarithm. With radial weight minus two and scalar-gradient entropy coupling minus one third, the exponential weight balances the gradient term in the shape equation. Integrating this weighted functional on the unchanged hemisphere gives quartic and quadratic divergences without a logarithm. We then choose two other exact bulk solutions with the same metric and scalar profile and compute their deformed surfaces numerically. The constant-prefactor surface reaches deeper than the hemisphere, while the exponential surface closes nearer the boundary. Subtracting the divergences with local counterterms at the surface endpoint, we obtain different finite entropies in a common scheme. Spherical entanglement therefore distinguishes interactions that support the same metric and scalar background.

\vfill {\footnotesize \href{mailto:twu49@illinois.edu}{twu49@illinois.edu}}
\thispagestyle{empty}
\pagebreak
\tableofcontents
\newpage

\section{Introduction}
\label{sec:intro}

We calculate the entropy of a spherical boundary region in Lovelock--Horndeski gravity and compare theories with the same AdS metric and scalar profile. In Einstein gravity, we obtain this entropy from the area of a surface ending on the entangling sphere~\cite{RyuTakayanagi2006}. The gravitational replica construction derives the surface prescription from the boundary reduced density matrix~\cite{LewkowyczMaldacena2013}. For an action with curvature interactions, the conical variation also involves curvature derivatives of the Lagrangian and the extrinsic curvature of the surface~\cite{IyerWald1994,Fursaev2013,Dong2014,Camps2014}. In Lovelock gravity, these contributions reduce to the intrinsic curvature of that surface~\cite{JacobsonMyers1993,deBoer2011,Hung2011}. Changing the action can therefore change the entropy assigned to a boundary region without changing the bulk metric.

Here we include scalar derivative interactions and an overall exponential dilaton coupling. The Einstein-tensor interaction contributes the scalar gradient along the entropy surface~\cite{CaceresMohanNguyen2017}. A dilaton that varies radially then changes the surface equation as well as the entropy. Multiplying the action by an exponential of the dilaton weights different radial positions in the entropy integral. We use the resulting functional to determine which couplings retain the hemispherical surface and how the surface changes when those couplings are varied.

We consider constant-prefactor and exponentially weighted five-dimensional Lovelock--Horndeski actions built from the same bulk operators. The bulk interactions arise in reductions of Lovelock and heterotic theories~\cite{VanAcoleyen2011,WuStone2026}. We solve the background equations for coupling families with an AdS metric and a linear dilaton. Applying the replica variation with a smooth scalar, we obtain the intrinsic-curvature contribution of Gauss--Bonnet gravity and the tangential scalar-gradient contribution of the Einstein-tensor interaction. The cubic scalar interaction affects the allowed background couplings. Its conical contribution cancels against its boundary term, leaving no direct localized entropy for the smooth scalar.

With the Gauss--Bonnet coupling set to zero, we express the surface equation in terms of the radial weight \(\sigma\) and scalar-gradient entropy coupling \(\eta\). Requiring a hemisphere to satisfy this equation at every radius fixes \((\sigma,\eta)=(0,0)\) or \((-2,-1/3)\). The zero pair gives the area functional. At the negative pair, the exponential weight cancels the scalar-gradient contribution to the shape equation, so the surface remains a hemisphere with a different entropy density. At other pairs, the connected extremal surface is deformed.

The two hemispheres allow us to evaluate the entropy integrals exactly. We renormalize the spherical entropy with counterterms determined by the surface near the boundary~\cite{GrahamWitten1999,TaylorWoodhead2016,TaylorWoodhead2018}. The area integral has a quadratic divergence and a logarithm, whereas the weighted integral has quartic and quadratic divergences with no logarithm. To examine the deformed surfaces, we choose two further solutions of the bulk equations with the same AdS radius and scalar slope. We integrate their surface equations from a smooth cap to the boundary sphere and find different cap depths. Applying the same endpoint-local subtraction prescription, we also obtain different finite entropies. The entropy thus depends on interaction data that the common background does not determine.

We first select the theories and their exact backgrounds in section~\ref{sec:theory}. We derive the entropy functional by conical variation in section~\ref{sec:replica} and vary the surface embedding in section~\ref{sec:shape}. Using this equation, we find and integrate the hemispheres in section~\ref{sec:hemisphere}. The boundary solution determines the entropy counterterms in section~\ref{sec:renormalization}; we use them for the numerical surfaces in section~\ref{sec:numerics}. We relate the resulting entropies to the underlying couplings in section~\ref{sec:interpretation}.

\section{Actions and exact backgrounds}
\label{sec:theory}

We use the same bulk operators in the constant-prefactor and exponentially weighted theories:
\begingroup
\interdisplaylinepenalty=10000
\begin{align}
S_\chi=\frac1{2\kappa^2}\int_M\dd^5x\sqrt{-G}\,e^{\chi\lambda\phi}
\Bigl(&R+\alpha_0Y+\alpha_1\GB
+\alpha_2\mathbb G^{MN}\nabla_M\phi\nabla_N\phi\nonumber\\
&+\alpha_3Y\Box\phi+\alpha_4Y^2\Bigr),
\label{eq:action}
\end{align}
\endgroup
The choice \(\chi=0,1\) selects the prefactor. We write \(Y=(\nabla\phi)^2\), use \(\kappa^2=8\pi G_5\), and define the curvature tensors by
\begin{equation}
\GB=R_{MNPQ}R^{MNPQ}-4R_{MN}R^{MN}+R^2,\qquad
\mathbb G_{MN}=R_{MN}-\frac12G_{MN}R.
\end{equation}
We vary the entire action, including its exponential, to obtain the background equations. We denote the exponential coupling by \(b=\chi\lambda\) and its prefactor by \(W=e^{b\phi}\).

We seek exact solutions with an AdS metric and a dilaton linear in the domain-wall radial coordinate. In Poincar\'e coordinates, this scalar is logarithmic:
\begin{equation}
\dd s^2=\frac{\ell^2}{z^2}
\left(\dd z^2-\dd t^2+\dd r^2+r^2\dd\Omega_2^2\right),
\qquad
\phi=\phi_0+2\phi_s\log(z/\ell).
\label{eq:background}
\end{equation}
Substituting the scalar profile turns the exponential into a radial power. The entropy will depend on this power and on the following combinations of the bulk couplings:
\begin{equation}
W=e^{b\phi_0}(z/\ell)^\sigma,\qquad
\sigma=2b\phi_s,\qquad
\eta=\frac{2\alpha_2\phi_s^2}{\ell^2},\qquad
\gamma=\frac{4\alpha_1}{\ell^2}.
\label{eq:parameters}
\end{equation}
We calculate the entropy for a boundary ball of radius \(R\) on the slice \(t=0\).

We solve for the bulk couplings before extremizing the entropy, so that each surface belongs to an exact gravitational solution. In domain-wall coordinates, we introduce \(H=\dot A\) and \(p=\dot\phi\). Integrating the normal derivatives by parts reduces the radial action to the polynomial
\begin{align}
Q(H,p)={}&12H^2+8bHp+\alpha_0p^2-8\alpha_1H^4-32b\alpha_1H^3p
+6\alpha_2H^2p^2\nonumber\\
&+\frac83\alpha_3Hp^3+\left(\alpha_4-\frac{b\alpha_3}{3}\right)p^4.
\label{eq:Q}
\end{align}
The AdS solution has constant \(H=1/\ell\) and \(p=-2\phi_s/\ell\). Varying the radial scale factor, scalar and lapse then gives the algebraic background equations
\begin{equation}
(4H+bp)Q_H-4Q=0,\quad
(4H+bp)Q_p-bQ=0,\quad
HQ_H+pQ_p-Q=0.
\label{eq:bgEOM}
\end{equation}
Solving these equations gives the coupling families used in section~\ref{sec:numerics}. We evaluate the entropy combinations \eqref{eq:parameters} on these families, thereby imposing the bulk equations \eqref{eq:bgEOM} on the surface problem.

\section{The smooth-replica entropy functional}
\label{sec:replica}

\subsection{Conical variation}

We obtain the entropy by differentiating the gravitational action with respect to the replica opening angle. For the smooth cover \(M_n\) and its quotient \(\widehat M_n=M_n/\mathbb Z_n\), the replica prescription is
\begin{equation}
S=\left.(n\partial_n-1)I\Bigl(M_n\Bigr)\right|_{n=1}
=\left.\partial_n I\Bigl(\widehat M_n\Bigr)\right|_{n=1}.
\label{eq:replica}
\end{equation}
In taking this variation, we include the Dirichlet boundary terms of the action~\cite{Myers1987,PadillaSivanesan2012}, hold the boundary sources fixed and use a scalar smooth at the replica surface.

The conical variation of the Einstein term gives the area. Combining the conical and extrinsic-curvature terms of Gauss--Bonnet gravity gives the Jacobson--Myers intrinsic curvature. To evaluate the Einstein-tensor interaction, we separate the scalar gradient into \(Y=Y_\perp+Y_\parallel\). Its Ricci-tensor term contributes \(\alpha_2Y_\perp/2\), while the term \(-RY/2\) contributes \(-\alpha_2(Y_\perp+Y_\parallel)/2\). Adding them removes the normal-gradient contribution and gives \(-\alpha_2Y_\parallel/2\). We thus obtain
\begin{equation}
S_\Sigma=\frac{2\pi}{\kappa^2}\int_\Sigma\dd^3y\,\sqrt h\,W
\left(1+2\alpha_1\mathcal R_\Sigma
-\frac{\alpha_2}{2}(D_\Sigma\phi)^2\right).
\label{eq:entropy}
\end{equation}

For the cubic scalar interaction, we include the boundary term
\begin{equation}
\mathcal B_3=-\alpha_3\left(v(D\phi)^2+\frac{v^3}{3}\right),
\qquad v=n^M\nabla_M\phi.
\label{eq:B3}
\end{equation}
To take the shrinking-tube limit around the regulated cone, we write the smooth scalar in transverse Cartesian coordinates:
\begin{equation}
\phi(x^a,y)=\phi_\Sigma(y)+x^a\phi_a(y)+O(|x|^2).
\end{equation}
The transverse expansion keeps the normal derivative finite. Integrating \(Y\Box\phi\) by parts produces a tube flux, which cancels against \eqref{eq:B3}. The remaining contribution to the angle variation is \(O(\varrho\log\varrho)\) and vanishes as the tube radius \(\varrho\) tends to zero. The direct cubic contribution is therefore
\begin{equation}
S_3^{\rm direct}=0.
\label{eq:cubiczero}
\end{equation}
The kinetic and quartic scalar interactions likewise have zero localized conical contribution. They enter the entropy \eqref{eq:entropy} by determining the background scalar and the allowed coupling families.

\subsection{Surface boundary completion}

At a finite radial cutoff, we add the boundary term required by fixed-endpoint variation of the intrinsic-curvature functional \eqref{eq:entropy}:
\begin{equation}
S_{\partial\Sigma}^{\rm JM}
=\frac{8\pi\alpha_1}{\kappa^2}
\int_{\partial\Sigma_\epsilon}\dd^2y\sqrt{\gamma_\partial}\,W\,k_\Sigma.
\label{eq:JMboundary}
\end{equation}
We use \(k_\Sigma\) for the extrinsic-curvature trace of \(\partial\Sigma_\epsilon\) within \(\Sigma\). This boundary contribution cancels the normal derivatives of the induced-metric variation. Adding \eqref{eq:entropy} and \eqref{eq:JMboundary}, we obtain the regulated entropy \(S_{\rm reg}\) at \(z=\epsilon\).

\section{Extremal surfaces}
\label{sec:shape}

\subsection{Covariant shape equation}

We find the entropy surface by varying its embedding in the functional
\begin{equation}
I_\Sigma=\int_\Sigma\sqrt h\,W\mathcal L_\Sigma,\qquad
\mathcal L_\Sigma=1+2\alpha_1\mathcal R_\Sigma-\frac{\alpha_2}{2}(D\phi)^2.
\end{equation}
At fixed embedding, we define the metric and scalar responses by
\begin{equation}
\tau^{ij}=-\frac2{\sqrt h}\frac{\delta I_\Sigma}{\delta h_{ij}},
\qquad j_\phi=\frac1{\sqrt h}\frac{\delta I_\Sigma}{\delta\phi}.
\end{equation}
Varying the weighted curvature and scalar-gradient terms gives
\begin{align}
\tau^{ij}={}&-Wh^{ij}
+4\alpha_1\left(W\mathcal G_\Sigma^{ij}
+(h^{ij}D^2-D^iD^j)W\right)\nonumber\\
&+\alpha_2W\left(\frac12h^{ij}(D\phi)^2-D^i\phi D^j\phi\right),\label{eq:tau}\\
j_\phi={}&bW\mathcal L_\Sigma+\alpha_2D_i(WD^i\phi).
\label{eq:j}
\end{align}
Moving the surface along a normal changes its induced metric by \(\delta_\perp h_{ij}=-2K_{aij}\zeta^a\) and its scalar value by \(\delta_\perp\phi=\zeta^an_a^M\nabla_M\phi\). Substituting these changes into the functional variation, we obtain the embedding equation
\begin{equation}
\tau^{ij}K_{aij}+j_\phi n_a^M\nabla_M\phi=0.
\label{eq:shape}
\end{equation}
In varying the weighted curvature term, we differentiate \(W\) to obtain the derivative terms in \eqref{eq:tau}. We include the scalar response \eqref{eq:j} because normal motion changes the dilaton pulled back to the surface.

\subsection{Spherical reduction}

We impose spherical symmetry and write the embedding as \(z=z(r)\). Pulling back the AdS metric and the dilaton gives
\begin{equation}
\dd s_\Sigma^2=\frac{\ell^2}{z^2}
\left((1+z'^2)\dd r^2+r^2\dd\Omega_2^2\right),
\qquad
(D_\Sigma\phi)^2=\frac{4\phi_s^2}{\ell^2}\frac{z'^2}{1+z'^2}.
\label{eq:induced}
\end{equation}
The radial and angular scale factors are \(A=\ell\sqrt{1+z'^2}/z\) and \(B=\ell r/z\). We use them to evaluate the intrinsic curvature:
\begin{equation}
\mathcal R_\Sigma=\frac2{B^2}-\frac{4B''}{A^2B}
+\frac{4A'B'}{A^3B}-\frac{2B'^2}{A^2B^2}.
\label{eq:Rsigma}
\end{equation}
Integrating over the angular sphere gives the overall normalization
\begin{equation}
\mathcal N=\frac{8\pi^2\ell^{3-\sigma}e^{b\phi_0}}{\kappa^2}.
\label{eq:N}
\end{equation}
We integrate the curvature term by parts and cancel its endpoint contribution with \eqref{eq:JMboundary}. This removes the second embedding derivative from the functional. Near the boundary, we use the inverse profile \(r=r(z)\) and its slope \(w=r'(z)\) to write the reduced density as
\begin{align}
L_r=z^{\sigma-3}\biggl(
&r^2\left(\sqrt{1+w^2}-\frac{\eta}{\sqrt{1+w^2}}\right)\nonumber\\
&+\frac{\gamma}{\sqrt{1+w^2}}
\left(z^2(1+2w^2)+2(\sigma-1)zrw+(1-2\sigma)r^2\right)
\biggr).
\label{eq:Lr}
\end{align}
To describe the cap, we instead keep the radial coordinate along the boundary as the independent variable. Writing \(v=z'(r)\), we obtain
\begin{align}
L_z=z^{\sigma-3}\biggl(
&r^2\left(\sqrt{1+v^2}-\frac{\eta v^2}{\sqrt{1+v^2}}\right)\nonumber\\
&+\frac{\gamma}{\sqrt{1+v^2}}
\left(z^2(2+v^2)+2(\sigma-1)zrv+(1-2\sigma)r^2v^2\right)
\biggr).
\label{eq:Lz}
\end{align}
In either chart the regulated entropy is \(S_{\rm reg}=\mathcal N\int L\). Varying this first-derivative density gives a second-order embedding equation. We use the boundary chart to extract the divergent entropy and the cap chart to impose smooth closure.

\subsection{Center expansion and the scalar-gradient interaction}

We now set \(\alpha_1=0\) and examine the change of shape caused by the scalar-gradient interaction. The reduced density depends on the slope through
\begin{equation}
f_\eta(v)=\sqrt{1+v^2}-\eta\frac{v^2}{\sqrt{1+v^2}},
\qquad L_z=r^2z^{\sigma-3}f_\eta(z').
\label{eq:f}
\end{equation}
Varying this density, we find
\begin{equation}
\frac{\dd}{\dd r}\left(r^2z^{\sigma-3}f'_\eta(z')\right)
-(\sigma-3)r^2z^{\sigma-4}f_\eta(z')=0,
\label{eq:EL}
\end{equation}
Solving for the second radial derivative gives
\begin{equation}
z''=\frac{(\sigma-3)(f_\eta-vf'_\eta)/z-2f'_\eta/r}{f''_\eta},
\qquad v=z'.
\label{eq:acceleration}
\end{equation}
We differentiate the slope function explicitly:
\begin{equation}
f'_\eta(v)=\frac{v\Bigl(1-2\eta+(1-\eta)v^2\Bigr)}{(1+v^2)^{3/2}},
\qquad
f''_\eta(v)=\frac{1-2\eta+(1+\eta)v^2}{(1+v^2)^{5/2}}.
\label{eq:slopederivatives}
\end{equation}
Smooth closure at the center fixes the first derivative to zero and permits the even expansion
\begin{equation}
z(r)=z_*+d_2r^2+d_4r^4+\cdots,\qquad z'(0)=0.
\label{eq:center}
\end{equation}
We insert the cap series into \(E=\partial_zL_z-\dd(\partial_{z'}L_z)/\dd r\) and collect its leading power:
\begin{equation}
E=z_*^{\sigma-4}\left(\sigma-3-6(1-2\eta)d_2z_*\right)r^2+O(r^4).
\label{eq:centerResidual}
\end{equation}
Setting this coefficient to zero determines the bending at the cap:
\begin{equation}
d_2=\frac{\sigma-3}{6z_*(1-2\eta)}
=\frac{\ell^2(\sigma-3)}
{6z_*(\ell^2-4\alpha_2\phi_s^2)}.
\label{eq:d2}
\end{equation}
Using the cap curvature in the next coefficient of \eqref{eq:EL}, we obtain
\begin{equation}
d_4=-\frac{(\sigma-3)^2\Bigl(15-60\eta-2\sigma+8\eta\sigma+12\eta^2\sigma\Bigr)}
{1080(1-2\eta)^4z_*^3}.
\label{eq:d4}
\end{equation}
We can continue the cap series by solving the successive even powers. In \eqref{eq:d2}, the slope Hessian fixes the denominator and makes the dependence of the cap curvature on the scalar derivative coupling explicit.

For a regular surface equation, we choose couplings with a nonzero slope Hessian. From \eqref{eq:slopederivatives}, we find the interval of strict convexity:
\begin{equation}
f''_\eta(v)>0\ \text{for every finite real }v
\quad\Longleftrightarrow\quad -1\le\eta<\frac12.
\label{eq:Legendre}
\end{equation}
Throughout this interval, the denominator of \eqref{eq:acceleration} stays positive at every finite slope. We can therefore evolve the cap data with a nondegenerate second-order equation.

\section{Exact hemispherical loci}
\label{sec:hemisphere}

\subsection{Classification}

With the Gauss--Bonnet coupling still zero, we determine when the exact surface is a hemisphere by substituting
\begin{equation}
z(r)=\sqrt{R^2-r^2}.
\label{eq:hemisphere}
\end{equation}
The hemispherical profile gives \(v=-r/z\) and \(z''=-(1+v^2)/z\). Its substitution in \eqref{eq:EL} leaves the residual
\begin{equation}
\left.\frac{E}{r^2z^{\sigma-4}}\right|_{\rm hemi}
=\frac{\sigma-6\eta+\Bigl(\sigma+(\sigma-4)\eta\Bigr)v^2}
{(1+v^2)^{3/2}}.
\label{eq:hemiResidual}
\end{equation}
The slope varies along the hemisphere. To set the residual to zero on the whole surface, we equate the constant and slope-dependent numerator coefficients to zero; the denominator is everywhere positive. This gives
\begin{equation}
\sigma-6\eta=0,\qquad \sigma+(\sigma-4)\eta=0.
\label{eq:hemiConditions}
\end{equation}
Solving these two algebraic equations, we find
\begin{equation}
(\sigma,\eta)=(0,0),\qquad
(\sigma,\eta)=\left(-2,-\frac13\right).
\label{eq:hemiLoci}
\end{equation}
Both pairs lie in the convex interval \eqref{eq:Legendre}. The zero pair yields the area functional. For the negative pair, the radial weight balances the scalar-gradient contribution in the embedding equation, while their contributions to the entropy remain. We realize this weighted hemisphere on an exact bulk coupling family:
\begin{equation}
\ell=1,\quad\phi_s=\frac12,\quad b=-2,\quad\alpha_1=0,\quad\alpha_2=-\frac23,\quad
\alpha_3=\frac{44-\alpha_0}{6},\quad\alpha_4=\frac{28-2\alpha_0}{3}.
\label{eq:secondLocusBulk}
\end{equation}
Substitution in the metric, scalar and lapse equations leaves \(\alpha_0\) free. Every member of the family thus supports the background of the weighted hemisphere.

For the numerical examples below, we use \(\eta=1/20\). Evaluating the numerator of \eqref{eq:hemiResidual} gives
\begin{equation}
-\frac3{10}-\frac15v^2\quad(\sigma=0),\qquad
\frac7{10}+\frac{17}{20}v^2\quad(\sigma=1).
\label{eq:sampleResiduals}
\end{equation}
Neither numerator vanishes along the hemisphere. We therefore solve for deformed connected surfaces in these examples.

\subsection{Analytic entropy integrals}

We integrate the entropy on the hemispheres down to the cutoff \(z=\epsilon\). Introducing \(x=1-\epsilon^2/R^2\), we express both integrals as
\begin{equation}
S_{\rm reg}
=\frac{\mathcal N R^\sigma}{2}
\left(
B_x\left(\frac32,\frac{\sigma-2}{2}\right)
-\eta B_x\left(\frac52,\frac{\sigma-2}{2}\right)
\right),
\label{eq:betaIntegral}
\end{equation}
Here \(B_x\) denotes the incomplete beta function. Evaluating it for the unweighted area functional gives
\begin{align}
S_{\rm reg}^{(0,0)}
&=\frac{\mathcal N}{2}
\left(\frac{R\sqrt{R^2-\epsilon^2}}{\epsilon^2}
-\operatorname{arctanh}\sqrt{1-\epsilon^2/R^2}\right)\nonumber\\
&=\mathcal N\left(
\frac{R^2}{2\epsilon^2}-\frac12\log\frac{2R}{\epsilon}
-\frac14+O(\epsilon^2/R^2)\right).
\label{eq:EinsteinIntegral}
\end{align}
At the negative coupling pair, we integrate the exponentially weighted density including its scalar-gradient contribution and obtain
\begin{align}
S_{\rm reg}^{(-2,-1/3)}
&=\mathcal N\frac{(R^2-\epsilon^2)^{3/2}}{3R\epsilon^4}\nonumber\\
&=\mathcal N\left(
\frac{R^2}{3\epsilon^4}-\frac1{2\epsilon^2}
+\frac1{8R^2}+O(\epsilon^2/R^4)\right).
\label{eq:secondIntegral}
\end{align}
The leading divergence is quartic, and the exact integral contains no logarithm. Subtracting the displayed power divergences gives \(\mathcal N/(8R^2)\) in the integral-subtraction scheme. The numerical entropies below are defined by endpoint-local counterterms, with the finite local terms fixing the relation between the two prescriptions.

\subsection{The constant-weight Lovelock hemisphere}

We can also retain a hemisphere at nonzero Gauss--Bonnet coupling. For \(\sigma=0\) and \(\alpha_2\phi_s^2=0\), the hemisphere is totally geodesic with constant intrinsic curvature and solves the Lovelock embedding equation. We add \eqref{eq:JMboundary} and the endpoint-local counterterms to obtain its finite entropy:
\begin{equation}
S_{\rm ren}^{\rm hemi}
=\frac{2\pi^2\ell e^{b\phi_0}}{\kappa^2}
\left(\ell^2+4\alpha_1
+(24\alpha_1-2\ell^2)\log\frac{2R}{\mu_z}\right).
\label{eq:GBhemisphere}
\end{equation}
Taking the derivative with respect to the ball radius isolates the logarithmic coefficient:
\begin{equation}
\frac{\partial S_{\rm ren}^{\rm hemi}}{\partial\log R}
=\frac{4\pi^2\ell e^{b\phi_0}}{\kappa^2}(12\alpha_1-\ell^2).
\label{eq:hemiLog}
\end{equation}
We used the fixed asymptotic radius to subtract the divergence in \eqref{eq:EinsteinIntegral}. At \(\alpha_1=0\), the prescription in \eqref{eq:GBhemisphere} evaluates the area counterterm on the endpoint sphere, where \(r_\epsilon^2=R^2-\epsilon^2\). The subleading radius correction produces the different finite constant.

\section{Boundary recursion and entropy renormalization}
\label{sec:renormalization}

\subsection{Source-local embedding}

We determine the divergent entropy from the part of the surface fixed by the boundary ball. Expanding the equation derived from \eqref{eq:Lr} in radial powers, we obtain
\begin{equation}
r(z)=R+c_2z^2+c_{\rm resp}z^{4-\sigma}
+c_4^{\rm loc}z^4+\cdots
\label{eq:UV}
\end{equation}
for distinct local and response powers. The exponential weight \(\sigma\) shifts the power carrying the response of the interior surface. We solve the leading local equation for the boundary bending coefficient:
\begin{equation}
c_2=\frac{1-\eta-\gamma(1-\sigma+\sigma^2)}
{(\sigma-2)R\Bigl(1+\eta+\gamma(-1+2\sigma)\Bigr)}.
\label{eq:c2}
\end{equation}
We linearize the surface equation near the boundary to determine the homogeneous deformation powers:
\begin{equation}
\delta r\sim z^m,\qquad m(m+\sigma-4)=0.
\label{eq:indicial}
\end{equation}
The interior cap fixes \(c_{\rm resp}\). Away from coincident powers, we solve successively for the local coefficients using the boundary equation. These source-dependent coefficients determine the entropy divergences.

At \(\sigma=0\) and \(\sigma=2\), the response power meets a local power. We then include the logarithmic terms allowed by the boundary equation:
\begin{align}
r(z)&=R+c_2z^2
+z^4\left(c_{\rm resp}+c_{4\log}\log(z/\mu_z)\right)+\cdots,
&&\sigma=0,\nonumber\\
r(z)&=R+z^2\left(c_{\rm resp}+c_{2\log}\log(z/\mu_z)\right)+\cdots,
&&\sigma=2.
\label{eq:UVlogs}
\end{align}
The logarithmic coefficients follow from the corresponding resonant source terms. The response power can also coincide with higher even local powers. We use the local power series with nonresonant weights and nonzero denominators in \eqref{eq:c2}; degenerate couplings require solving the leading surface equation with a different expansion.

\subsection{Counterterms at the physical endpoint}

We place the counterterms on the actual endpoint sphere of radius \(r_\epsilon=r(\epsilon)\). Its weighted area and integrated curvature provide the local subtraction terms:
\begin{equation}
\mathfrak B_0=\frac{8\pi^2\ell^{2-\sigma}e^{b\phi_0}}{\kappa^2}
r_\epsilon^2\epsilon^{\sigma-2},\qquad
\mathfrak B_2=\frac{16\pi^2\ell^{-\sigma}e^{b\phi_0}}{\kappa^2}\epsilon^\sigma.
\label{eq:CTbasis}
\end{equation}
For \(\sigma>-2\), these two terms cancel the divergent entropy when combined as
\begin{equation}
S_{\rm ct}^{\Sigma}=C_0^\Sigma(\sigma)\mathfrak B_0
+C_2^\Sigma(\sigma)\mathfrak B_2,
\label{eq:CT}
\end{equation}
We obtain the area coefficient
\begin{equation}
C_0^\Sigma(\sigma)=
\begin{cases}
\displaystyle\frac{\alpha_1(4-8\sigma)-2\alpha_2\phi_s^2+\ell^2}
{(\sigma-2)\ell},&\sigma<2,\\[2mm]
\displaystyle\frac{\ell^2-12\alpha_1-2\alpha_2\phi_s^2}{\ell}
\log(\epsilon/\mu_z),&\sigma=2,\\[2mm]
0,&\sigma>2,
\end{cases}
\label{eq:C0surface}
\end{equation}
and the curvature coefficient
\begin{equation}
C_2^\Sigma(\sigma)=
\begin{cases}
C_2^{\rm pow}(\sigma),&-2<\sigma<0,\\
\displaystyle\frac{\ell^3}{2}\mathcal D_2(0)\log(\epsilon/\mu_z),&\sigma=0,\\
0,&\sigma>0.
\end{cases}
\label{eq:C2surface}
\end{equation}
We evaluate the rational coefficients in appendix~\ref{app:CT}. For \(\alpha_1=0\), we determine the logarithmic curvature subtraction from
\begin{equation}
\mathcal D_2(0)
=-\frac{(\ell^2-2\alpha_2\phi_s^2)^2}
{2\ell^2(\ell^2+2\alpha_2\phi_s^2)}.
\label{eq:D20}
\end{equation}

To calculate these coefficients, we substitute the local surface solution into the entropy density. Surfaces in one theory with the same boundary sources have the same local subtraction. Their density near the boundary takes the form
\begin{equation}
L_r=z^{\sigma-3}(D_0+D_2z^2+\cdots),\qquad
D_0=R^2\Bigl(1-\eta+\gamma(1-2\sigma)\Bigr).
\label{eq:densityUV}
\end{equation}
We integrate the divergent terms of the density, factor out the common entropy normalization and match the subtraction to \(A_0r_\epsilon^2\epsilon^{\sigma-2}+A_2\epsilon^\sigma\). The required coefficients are
\begin{equation}
A_0=\frac{D_0}{R^2(\sigma-2)},\qquad
A_2=\frac{D_2}{\sigma}-2Rc_2A_0,
\label{eq:matching}
\end{equation}
The bending of the surface fixes the subleading density coefficient:
\begin{equation}
D_2=\gamma+2Rc_2(1-\eta-\gamma)+2R^2c_2^2\Bigl(1+\eta+\gamma(2\sigma-1)\Bigr).
\label{eq:D2compact}
\end{equation}
As the endpoint radius changes with the cutoff, its area counterterm contributes to the subleading subtraction. We include this radius correction when matching the power divergences. At resonant weights, we instead match the logarithmic density terms to obtain \eqref{eq:C0surface} and \eqref{eq:C2surface}.

Adding the local subtraction and removing the cutoff defines the finite entropy:
\begin{equation}
S_{\rm ren}=\lim_{\epsilon\to0}
\left(S_{\rm reg}(\epsilon)+S_{\rm ct}^{\Sigma}(\epsilon)\right).
\label{eq:Sren}
\end{equation}
We use this endpoint-local prescription for the renormalized replica entropy~\cite{TaylorWoodhead2016}. At \(\sigma=-2\), higher local terms can contribute divergences. The exact weighted-hemisphere integral \eqref{eq:secondIntegral} determines all of them for that surface.

\section{Numerical connected surfaces}
\label{sec:numerics}

\subsection{Bulk-supported examples}

We now compare deformed surfaces in two theories that admit the same AdS metric and dilaton. We set \(\ell=R=\kappa^2=1\), \(\phi_0=0\), \(\phi_s=1/2\), and \(\mu_z=1\). Fixing \(\alpha_1=0\) and \(\alpha_2=1/10\), we solve the bulk equations~\eqref{eq:bgEOM} for the constant-prefactor family:
\begin{equation}
\alpha_3=\frac{129}{20}-\frac{\alpha_0}{4},\qquad
\alpha_4=\frac{63}{5}-\alpha_0,\qquad \chi=0,
\label{eq:F1family}
\end{equation}
Solving the same background equations with the exponential prefactor gives
\begin{equation}
\alpha_3=\frac{307-20\alpha_0}{60},\qquad
\alpha_4=\frac{161-16\alpha_0}{12},\qquad \chi=\lambda=1.
\label{eq:Expfamily}
\end{equation}
From each family we select a member with explicit bulk couplings:
\begin{align}
(\alpha_0,\alpha_1,\alpha_2,\alpha_3,\alpha_4)_{\rm F1}
&=\left(-1,0,\frac1{10},\frac{67}{10},\frac{68}{5}\right),\nonumber\\
(\alpha_0,\alpha_1,\alpha_2,\alpha_3,\alpha_4)_{\rm Exp}
&=\left(0,0,\frac1{10},\frac{307}{60},\frac{161}{12}\right).
\label{eq:samples}
\end{align}
These solutions share the gradient coupling \(\eta=1/20\), while their prefactors give \(\sigma=0,1\). Substitution in the cap expansion gives
\begin{equation}
d_2^{\rm F1}=-\frac5{9z_*},\qquad
d_2^{\rm Exp}=-\frac{10}{27z_*}.
\label{eq:samplecenters}
\end{equation}
Both examples have a positive finite-slope Hessian by \eqref{eq:Legendre}. We can vary \(\alpha_0\) within \eqref{eq:F1family} or \eqref{eq:Expfamily} while adjusting the cubic and quartic couplings along that family. These correlated changes preserve the metric and dilaton, as well as the entropy functional and its extremal surfaces.

Using the boundary coefficients for these two solutions, we obtain the endpoint counterterms
\begin{align}
S_{\rm ct}^{\rm F1}
&=-\frac{19\pi^2r_\epsilon^2}{5\epsilon^2}
-\frac{361\pi^2}{105}\log(\epsilon/\mu_z),\nonumber\\
S_{\rm ct}^{\rm Exp}
&=-\frac{38\pi^2r_\epsilon^2}{5\epsilon}.
\label{eq:sampleCT}
\end{align}
The constant-prefactor theory retains the area divergence and a logarithm. For the exponential theory, the radial weight changes the leading divergence to \(1/\epsilon\).

\subsection{Boundary-value problem}

We determine the connected surface by imposing smooth closure at the cap and anchoring it on the unit ball at the cutoff. Starting at a small \(\delta\), we integrate \eqref{eq:acceleration} with the cap data \eqref{eq:center}. We locate the first crossing \(z(r_\epsilon)=\epsilon\) and vary the cap depth \(z_*\) until \(r_\epsilon=1\). Removing the cutoff takes this ball to the unit asymptotic boundary ball. On each resulting surface, we integrate the entropy and add the endpoint counterterms.

We repeat the boundary-value solution at six cutoffs, starting from \(\epsilon=0.04\) and halving it at each step. Table~\ref{tab:results} records the cap depths and subtracted entropies \(S_{\rm sub}=S_{\rm reg}+S_{\rm ct}^{\Sigma}\). The reference hemisphere has unit asymptotic radius and cap depth one. The constant-prefactor solution extends beyond it, while the exponential solution closes nearer the boundary.

\begin{table}[t]
\centering
\begin{tabular}{@{}r r r r r@{}}
\toprule
\(\epsilon\)&\(z_*^{\rm F1}\)&\(S_{\rm sub}^{\rm F1}\)&\(z_*^{\rm Exp}\)&\(S_{\rm sub}^{\rm Exp}\)\\
\midrule
0.04000&1.0533932057&-8.2438738636&0.8342072278&-116.4881736773\\
0.02000&1.0528220378&-8.2300271599&0.8333248840&-119.0744320895\\
0.01000&1.0526791969&-8.2265635159&0.8331015827&-120.3991778238\\
0.00500&1.0526434836&-8.2256974819&0.8330454096&-121.0696304295\\
0.00250&1.0526345551&-8.2254809657&0.8330313223&-121.4068991695\\
0.00125&1.0526323230&-8.2254268360&0.8330277949&-121.5760469976\\
\bottomrule
\end{tabular}
\caption{We compare the cap depths and subtracted entropies of a fixed endpoint ball at six cutoffs. The solutions use the bulk couplings \eqref{eq:samples} and endpoint counterterms \eqref{eq:sampleCT}. We round the displayed values.}
\label{tab:results}
\end{table}

\subsection{Continuum limit}

We extract the finite entropies using the leading residual powers \(O(\epsilon^2)\) and \(O(\epsilon)\). Successive differences under cutoff halving approach the corresponding ratios \(4\) and \(2\):
\begin{align}
\mathfrak r_{\rm F1}&=(3.997727,\ 3.999432,\ 3.999859,\ 3.999951),\nonumber\\
\mathfrak r_{\rm Exp}&=(1.952268,\ 1.975898,\ 1.987888,\ 1.993929).
\label{eq:ratios}
\end{align}
We cancel these residual powers by Richardson extrapolation on the sequence \(\epsilon_{i+1}=\epsilon_i/2\):
\begin{equation}
\mathcal R_i^{(0)}=S_{\rm sub}(\epsilon_i),\qquad
\mathcal R_i^{(k)}
=\frac{2^{p+k-1}\mathcal R_{i+1}^{(k-1)}-\mathcal R_i^{(k-1)}}
{2^{p+k-1}-1},
\label{eq:Richardson}
\end{equation}
We use \(p=2\) for the constant-prefactor sequence and \(p=1\) for the exponential sequence. Extrapolating the six unrounded values, we obtain
\begin{equation}
S_{\rm ren}^{\rm F1}=-8.22540879270(3),\qquad
S_{\rm ren}^{\rm Exp}=-121.74553822(1).
\label{eq:numericalS}
\end{equation}
The parentheses denote the sensitivity to the cutoff window: about \(2.9\times10^{-11}\) and \(7.4\times10^{-9}\), respectively.

\begin{figure}[t]
\centering
\includegraphics[width=\textwidth]{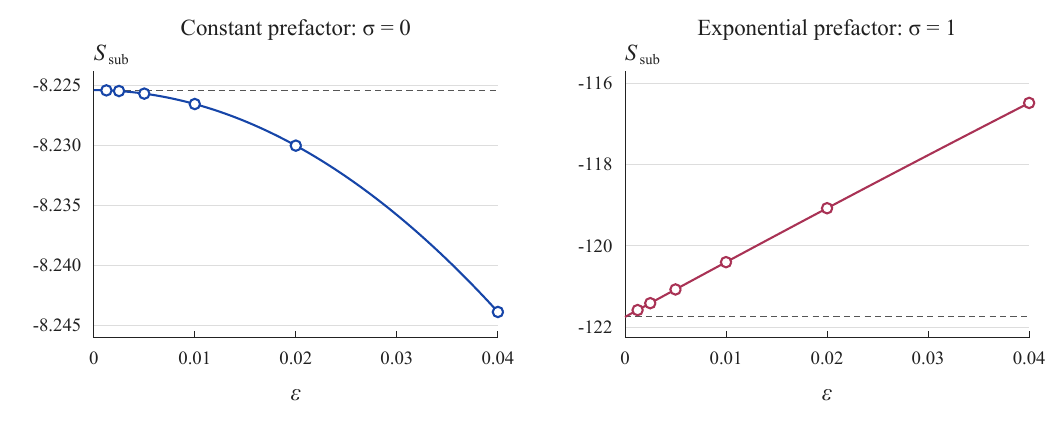}
\caption{We plot the subtracted spherical entropies as the radial cutoff is removed. The points use the endpoint-local prescription of table~\ref{tab:results}, and the dashed lines mark the extrapolated limits \eqref{eq:numericalS}. Connecting curves guide the eye.}
\label{fig:convergence}
\end{figure}

\section{Entanglement and the underlying interactions}
\label{sec:interpretation}

We have compared the bulk couplings \eqref{eq:samples} on a common AdS metric and scalar slope. The two prefactors assign different radial weights \(\sigma\) to the entropy integral and produce different cap depths. The gradient coupling \(\eta\) determines how the density varies with slope and changes the cap curvature. The surface thus measures interactions beyond those needed to specify the background.

The exact pairs \eqref{eq:hemiLoci} show that the entropy can change even when the extremal shape is unchanged. In the \(\alpha_1=0\) theory, the exponential weight compensates the scalar-gradient term in the shape equation; both still contribute to the value of the functional. For generic \((\sigma,\eta)\), the numerator coefficients in \eqref{eq:hemiResidual} cannot vanish together, and the surface deforms. The sphere-to-hyperbolic-space map of a vacuum CFT~\cite{CasiniHuertaMyers2011} acts on the complete background. In a theory with a running dilaton, this transformation includes the scalar and its source.

We compare the finite entropies \eqref{eq:numericalS} with the same normalization and endpoint-local prescription. Adding finite covariant surface terms shifts the constant parts of the entropy. The boundary equation fixes the constant-weight logarithmic coefficient. For two saddles in one theory with identical sources, their counterterms cancel in the entropy difference. Across the two theories studied here, we fix the common prescription to define the finite comparison.

For a higher-dimensional reduction, the parent parameters determine \(\alpha_i\) and \(\lambda\)~\cite{WuStone2026}, which fix the entropy combinations \((\sigma,\eta,\gamma)\) on the chosen background. The families \eqref{eq:F1family} and \eqref{eq:Expfamily} permit correlated variations of \(\alpha_0,\alpha_3,\alpha_4\) that preserve the background and entropy functional. Local holographic response~\cite{Wu2026HR} depends on further combinations, so it can supply complementary information about these interactions.

\section{Conclusions}

From the replica action, we obtained the spherical entropy functional for the constant- and exponential-prefactor Lovelock--Horndeski theories. After adding the curvature boundary term, we vary the full entropy functional to obtain the embedding equation. For a scalar smooth in the replica geometry, the cubic interaction contributes through the bulk background equations and has zero direct localized entropy. The near-boundary embedding determines the counterterms that renormalize the entropy.

We found two exact hemispherical coupling pairs with zero Gauss--Bonnet coupling. The usual area entropy has quadratic and logarithmic divergences. At the compensating exponential coupling pair, the weight and scalar-gradient interaction preserve the hemisphere and give quartic and quadratic divergences with no logarithm. We also found deformed connected surfaces on two exact bulk solutions with the same AdS radius and scalar slope. Their cap depths lie on opposite sides of the hemispherical depth, and their endpoint-renormalized entropies approach the distinct limits \eqref{eq:numericalS} in the common scheme.

These solutions show how spherical entanglement probes the scalar--tensor interactions on a fixed AdS background. The interactions can deform the surface and change its depth, or preserve the hemisphere while changing its entropy. The bulk coupling families also allow correlated changes of the kinetic, cubic and quartic interactions that preserve the background and the spherical entropy problem. The entropy functional determines the coupling combinations measured by the spherical observable, and the exact and numerical surfaces show their effects on the shape and entropy.

\appendix
\section{First-order surface reduction}
\label{app:surface}

We integrate the intrinsic-curvature term \eqref{eq:Rsigma} by parts to separate its boundary contribution:
\begin{equation}
AB^2W\mathcal R_\Sigma
=2AW+\frac{2WB'^2}{A}+\frac{4W'BB'}{A}
-4\frac{\dd}{\dd r}\left(\frac{WBB'}{A}\right).
\label{eq:surfaceIBP}
\end{equation}
We cancel the total derivative with \eqref{eq:JMboundary}. Substituting \(A=\ell\sqrt{1+z'^2}/z\), \(B=\ell r/z\), and \(W\propto z^\sigma\) in the remaining density produces the \(\gamma\) term of \eqref{eq:Lz}. Where \(z(r)\) is monotonic, we change variables to \(r(z)\) and obtain \eqref{eq:Lr}. We can vary either first-derivative density at fixed endpoints and cancel its entropy divergences with the local endpoint terms.

\section{Rational counterterm coefficients}
\label{app:CT}

We express the curvature counterterm using \(s=\sigma\), \(B=\alpha_2\phi_s^2\), and the coupling denominator
\begin{equation}
\Delta_s=\alpha_1(-4+8s)+2B+\ell^2.
\end{equation}
Solving the power-law matching equations gives
\begin{align}
C_2^{\rm pow}(s)=\frac{\ell}{(s-2)^2s\Delta_s}
\bigl\{&
-8\alpha_1^2\Bigl(6+s(-16+s(15+2(-3+s)s))\Bigr)
-(\ell^2-2B)^2\nonumber\\
&+2\alpha_1\Bigl(-6Bs^2+(8+s(-8+5s))\ell^2\Bigr)\bigr\}.
\label{eq:C2power}
\end{align}
To compute the density entering the matching equations, we insert the boundary embedding in \eqref{eq:Lr}:
\begin{align}
c_2(s)&=\frac{1-\eta-\gamma(1-s+s^2)}{(s-2)R\Bigl(1+\eta+\gamma(2s-1)\Bigr)},\nonumber\\
\mathcal D_2(s)&=\gamma+2Rc_2(s)(1-\eta-\gamma)
+2R^2c_2(s)^2\Bigl(1+\eta+\gamma(2s-1)\Bigr).
\label{eq:D2}
\end{align}
Substituting these coefficients in \eqref{eq:matching} and using \(C_2^{\rm pow}=\ell^3A_2/2\), we recover \eqref{eq:C2power}. At \(s=0\), integration of the density produces the logarithmic counterterm \eqref{eq:C2surface}. We use the rational expression with nonzero denominators, and determine the logarithmic coefficients at coincident local and response powers from the surface equation.

\end{document}